\documentclass[a4paper,UKenglish,cleveref, autoref, thm-restate]{lipics-v2021}

\usepackage{amsmath}
\usepackage{amsthm}
\usepackage{amssymb}
\usepackage{setspace}
\usepackage{enumerate}
\usepackage[parfill]{parskip}
\hypersetup{colorlinks=true, linkcolor=blue, urlcolor=blue, citecolor=blue}
\usepackage{xcolor}
\usepackage{graphicx}
\usepackage{caption}
\usepackage{rotating}
\usepackage{url}
\usepackage{comment}
\usepackage{xspace}
\usepackage[most]{tcolorbox}
\usepackage{ragged2e}
\usepackage[ruled]{algorithm}
\usepackage[noend]{algpseudocode}
\usepackage{thm-restate}

\pdfoutput=1 
\hideLIPIcs  

\title{A PTAS for Square Covering in Orthogonal Polygonal Domains via \textit{Continuous Local Search}} 

\author{Reilly Browne}{Dartmouth College, United States of America \and \url{http://rajalo.github.io} }{reilly.browne.gr@dartmouth.edu}{https://orcid.org/0000-0003-3725-5245}{}

\authorrunning{R. Browne} 

\Copyright{Reilly Browne} 

\ccsdesc[500]{Theory of computation~Computational geometry}
\ccsdesc[500]{Theory of computation~Packing and covering problems}
\ccsdesc[500]{Theory of computation~Approximation algorithms analysis}
\keywords{Polygon covering, planar support, local search} 

\category{} 

\relatedversion{} 

\acknowledgements{}

\nolinenumbers 

\EventEditors{}
\EventNoEds{0}
\EventLongTitle{}
\EventShortTitle{}
\EventAcronym{}
\EventYear{}
\EventDate{}
\EventLocation{}
\EventLogo{}

\SeriesVolume{}
\ArticleNo{}
\newtheorem{obs}[theorem]{Observation}

\newcommand{\R}{\mathcal{R}}

\renewcommand{\S}{\mathcal{S}}
\renewcommand{\epsilon}{\varepsilon}
\newcommand{\poly}{\text{poly}}

\newcommand{\SquareCover}{\textup{\textsc{SquareCover}}\xspace}
\newcommand{\SquareCoverEstimation}{\textup{\textsc{SquareCoverEstimation}}\xspace}

\definecolor{BrickRed}{rgb}{.72,0,0}
\def\EMPH#1{\emph{\textcolor{BrickRed} {#1}}}

\newcommand{\FinishCover}
{\hyperref[alg:finish_cover]{\textup{\textsc{FinishCover}}}\xspace}

\newcommand{\PartialCoverLP}{\textup{\textsc{PartialCoverLP}}\xspace}

\newcommand{\OPT}{\textup{\textsc{opt}}\xspace}

\newcommand{\ContinuousLocalSearch}{\hyperref[alg:continuous_local_search]{\textup{\textsc{ContinuousLocalSearch}}}\xspace}

\newcommand{\ContinuousLocalSearchRed}
{\textup{\textsc{ContinuousLocalSearch}}\xspace}

\newcommand{\EstimateSquareCover}
{\hyperref[alg:estimate_square_cover]{\textup{\textsc{EstimateSquareCover}}}\xspace}

\begin{document}

\maketitle

\begin{abstract}
 We give the first PTAS for finding the minimum cardinality cover of an orthogonal polygon $P$ with holes using arbitrary size axis-aligned squares. Our algorithm uses a simpler, more approachable version of the continuous local search technique used in Aamand, Abrahamsen, Browne, Goswami, Kasthurirangan, Kleist, Mitchell, Polishchuk and Stade [SOCG'26]. This expands the technique beyond coverage problems where the pieces are of constant diameter. Our algorithm returns a $(1+\epsilon)$-approximate square cover that runs in polynomial time with respect to the number of vertices of $P$ and the minimum number of squares required. Additionally, we give an estimation algorithm which can compute a \emph{number} which is within a $(1+\epsilon)$ factor of the minimum \emph{number} of squares to cover $P$ with runtime polynomial in just the number of vertices of $P$.
\end{abstract}

\section{Introduction}

We discuss the problem of covering an orthogonal polygon $P$ (with or without holes) with the minimum number of axis-aligned squares. The squares are allowed to be of any size, but each one must fit inside of $P$.  Formally, we seek to find a minimum cardinality set $\S$ of axis-aligned squares such that the union $\bigcup_{S\in\S} S = P$. We will refer to the problem as \EMPH{\SquareCover}, and present a polynomial time approximation scheme (PTAS) that depends on the number of vertices of the polygon $n$ and the number of squares in the optimal solution $\OPT$. 

\begin{restatable}[Construction Algorithm]{theorem}{outputsens}
\label{thm:outputsens}
    A $(1+\epsilon)$-approximation for \SquareCover can be computed in $O_\epsilon \left( (n+\OPT)^{O(\frac{1}{\epsilon^2})}\right)$ time.
\end{restatable}

We accomplish this using a technique which we refer to as \EMPH{\ContinuousLocalSearchRed}. The \emph{\ContinuousLocalSearch} technique adapts the classic \emph{k-local search} technique to set cover instances where the number of candidate sets is infinite. \emph{k-local search} is an algorithm technique where an arbitrary feasible solution is improved by iteratively swapping out $k+1$ sets from the cover with $k$ different sets. When the number of candidate sets $|\R|$ is finite, the procedure only has to na\"{i}vely consider $|\R|^{O(k)}$ many possible swaps. However, when $\R$ has infinite cardinality, more care is required.

The \emph{\ContinuousLocalSearch} framework rephrases the swap problem as a completion problem. Instead of brute force checking for swaps among infinite candidate sets, we consider the swap procedure to have two components: removal and completion. The removal procedure is still done naively: consider removing $k+1$ sets from the current feasible solution. Assuming the feasible solution $\S$ has finite cardinality, (as is the case in most natural instances of set cover) na\"{i}ve removal requires only $|\S|^{O(k)}$ iterations. 

The change is in the completion procedure, where the brute force replacement approach is not enough. For many problems, \SquareCover included, we cannot treat the selection of $k$ replacement sets as independent processes. The inclusion of one set $S$ affects the shape of the region that still has to be covered by the remaining $k-1$ sets. Instead, we consider the $k$ sets together in how they relate to each other. We make concrete the relationships between sets in a completion by defining a set of constraints. In the case of \SquareCover, the constraints describe the relative positions of the squares, specifically a set of linear constraints with small coefficients.  

Algorithmically, this allows the completion procedure to iterate over finitely many canonical solutions to constrained programs, sidestepping the need to check every individual candidate swap as in the classic replacement procedure. Specifically, we need that the total number of canonical solutions across all constrained programs is at most $n^{f(k)}$ for some computable function $f$. This keeps the runtime polynomial in $n$ for constant $k$. After at most $|\S|$-many iterations of the swap procedure, we land on a \emph{k-locally optimal} solution, which can be shown to be a $(1+\epsilon)$-approximation for the optimal set cover in many geometric families. Coverage with squares is one such family.

\subsection{Related Work}

\subsubsection*{Discrete local search}
Local search is a broad algorithmic technique which has found use in many problems, including maximum cut \cite{kleinberg2006algorithm}, facility location, and $k$-median \cite{arya2004local}. In particular, the $k$-swap style of local search that we consider in this paper has been found to be particularly useful for several instances of geometric set cover and set packing. 

Among discrete geometric set cover and packing problems, the most successful application of \emph{k-local search} so far has been towards set systems that exhibit the \textit{non-piercing} property. A \EMPH{non-piercing} set system $(U,\R)$ is a set system where for any two sets $R,R' \in \R$, the region $R \setminus R'$ is connected or empty. Govindarajan, Raman, Ray, and Roy \cite{NonpiercingPTAS} show that when the non-piercing regions are simply connected, \emph{k-local search} is a PTAS for both set cover and set packing. This was expanded to include non-piercing regions with holes by Raman and Ray \cite{ramanray}, and for families where the number of piercings are limited, by Banik, Raman, and Ray \cite{banikramanray}. Browne and Chang \cite{BrowneChang2026} give a structural result which implies that \emph{k-local search} also works when the sets are geodesic disks within a polygon. Mustafa and Ray \cite{Mustafa2010} showed that \emph{k-local search} is a PTAS for the \emph{hitting set} problem for non-piercing systems and halfspaces of $\mathbb{R}^3$. 

\SquareCover is not the first geometric set cover problem with an infinite candidate set $\R$ for which finding a \emph{k-locally optimal solution} gives a $(1+\epsilon)$ approximation. Basu Roy \cite{roy2025covering} showed that \emph{k-local search} can be used to obtain a PTAS for covering the \textit{boundary} of a simple orthogonal polygon with rectangles. In contrast to our \emph{\ContinuousLocalSearch} technique, they are able to reduce the instance to a set cover instance with a finite set family $\R$. They then show that a \emph{k-local optimal} solution on this set system is approximately optimal, and thus the na\"{i}ve algorithm suffices for their problem.

\subsubsection*{Continuous Local Search} Our \emph{\ContinuousLocalSearch} is much more inline with the technique used in Aamand, Abrahamsen, Browne, Goswami, Kasthurirangan, Kleist, Mitchell, Polishchuk and Stade\cite{Aamand_covering_2026}. 
They use the same framework of performing completion with a series of constrained programs, but with 2 key differences. Firstly, they explicitly solve their constrained programs using an LP-solver, whereas we sidestep this by iterating through a finite set of canonical solutions\footnote{As is explained below, this finite set of canonical solutions depends heavily on the current feasible \SquareCover solution, and thus we cannot reduce to a polynomial-size instance of finite set cover.}. Secondly, the definition of each of their constrained programs is much more complicated.
In their problem, the goal is to find a minimum cardinality cover of a polygon $P$ with connected regions that each fit inside an axis-aligned unit square. While the regions must be subsets of $P$, the actual squares that they use for checking the validity of the piece need not fit inside of $P$. This significantly complicates the relationships between regions in a completion. In contrast, our constrained programs are only concerned with the relative positions of vertical and horizontal edges of a set of squares (albeit of varying size). As such, we have dedicated this paper to giving a simpler explanation of the general \emph{\ContinuousLocalSearch} technique and how it gives an elegant PTAS for \SquareCover.


\subsubsection*{Square Cover}
\SquareCover is a fundamental polygon coverage problem with several applications. The most natural application has historically been noted in the efficient representation of images. Images that can be represented as the union of a small number of squares require less space to store, since, instead of storing the image as a set of individual pixels, a set of squares can be reported. Existing work has shown how to maintain such a representation given an efficient algorithm for computing a square cover, and early image representation technologies used this, notably the medial axis transform (MAT) \cite{mat} and Scott and Iyengar's Translation Invariant Data Structure (TID) \cite{tid}. 

It has been long known that an exact solution for \SquareCover in a simple orthogonal polygon can be computed in  $O(n + \OPT)$ time due to Bar-Yehuda and Ben-Hanoch \cite{BarYehudaLinear}. However, in  the case where holes are allowed, it is known that this version is NP-hard \cite{conn1991some,Aupperle1987Thesis,Aupperle1988Paper}. This leads us to instead resort to approximation. The only known prior work on approximation for the holes case is a folklore result attributed to Bar-Yehuda that achieves a 2-approximation that uses the simple polygon algorithm as a subroutine \cite{BarYehudaFolkloreCovering}. For non-orthogonal polygons with rotation allowed for the squares, there is a polynomial time algorithm that achieves a 14-factor \cite{levcopoulos1997approximation}, (assuming that all vertex angles are $\geq 90^\circ$, as otherwise there is no feasible solution).


\subsubsection*{Polygon covering}

We view \SquareCover as an intermediate step between older results on covering polygons with rectangles of arbitrary size \cite{KumarRamesh}
and recent work on covering polygons with ``small'' pieces \cite{AbrahamsenR2025,Aamand_covering_2026, BrowneK2026}.
The problem of covering an orthogonal polygon with rectangles has been long known to be APX-hard \cite{Berman1997}, ruling out the existence of a PTAS unless P=NP. There is a long-standing gap here, since the best known approximation algorithm is stuck at a $O(\sqrt{\log n})$-factor from Kumar and Ramesh \cite{KumarRamesh}, begging the question of whether a constant factor approximation algorithm is possible. 

In contrast, there have been several recent results on polygon covering problems where the regions are confined to have unit size, by varying metrics of size. Abrahamsen and Rasmussen \cite{AbrahamsenR2025} give constant factor approximations for several notions of small. Namely, they discuss coverage with pieces of unit geodesic diameter, pieces that fit inside of a unit square and pieces of unit perimeter. Browne and Kasthurirangan \cite{BrowneK2026} expand this by giving a constant factor approximation for pieces of unit geodesic \emph{radius} and improve the factor for geodesic diameter. The most related case to \SquareCover however is the case of pieces that fit inside of a unit square, as this has both NP-hardness \cite{abrahamsen2024hardness} and a PTAS \cite{Aamand_covering_2026} that uses \emph{\ContinuousLocalSearch}.

Despite being more visually similar to coverage with rectangles, there are 2 key properties that make the \SquareCover more similar to coverage with small pieces. The first property is a helpful structure: squares are \emph{non-piercing}, which means that locally optimal set covers are globally near-optimal. The non-piercing property doesn't necessarily hold for a family of rectangles, as can be shown with a simple pair of crossing rectangles. It does however hold for pieces that fit inside a unit square (with caveats) \cite{Aamand_covering_2026}.
The second property is a hurdle, the number of squares needed to cover $P$, \OPT, is not necessarily polynomial in the number of vertices of $P$. This means that algorithms that output an explicit solution can take superpolynomial time. This can be alleviated by considering implicit representations for the problem of \emph{estimating} the size of the optimal solution.


\subsubsection*{Estimating coverage}
Many polygon coverage problems have instances where the complexity of the solution can be very large with respect to the complexity of the input polygon. In these cases, if we simply want to enumerate the cardinality of the solution, then we would prefer to use an implicit representation to perform counting. 

In the case of covering a polygon with unit geodesic disks, Browne and Kasthurirangan \cite{BrowneK2026} give an algorithm where the set of disk centers are returned instead of explicitly constructing the geodesic disks. Each geodesic disk can have complexity $n$, so this greatly reduces the output complexity. However, in their problem $P$ can have arbitrary diameter and thus \OPT, the number of disk centers, can be much larger than $n$.

To avoid the dependence on \OPT entirely, different representations have been employed. For coverage of a polygon with small pieces, Abrahamsen and Rasmussen \cite{AbrahamsenR2025} and Aamand, Abrahamsen, Browne, Goswami, Kasthurirangan, Kleist, Mitchell, Polishchuk and Stade\cite{Aamand_covering_2026} both give methods for maintaining an estimated count of the number of required pieces. This is done by identifying large regions of the polygon where near-optimal coverages have predictable cardinalities and using an explicit algorithm only on the more delicate regions of the polygon. We use a similar method for our corresponding \emph{estimation} problem, \SquareCoverEstimation. 

\begin{figure}[ht]
    \centering
    \includegraphics[width=0.5\linewidth,page=11]{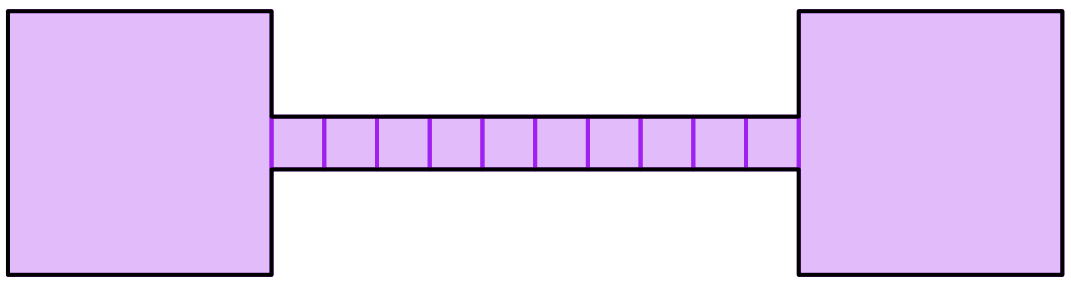}
    \caption{An example polygon where many squares are needed due to a skinny corridor.}
    \label{fig:skinny}
\end{figure}

In our problem, the issue is not the size of the regions, but rather the ``skinniness'', since large square regions can be covered efficiently but ``skinny'' corridors require many squares to cover. We give an example polygon in Figure~\ref{fig:skinny}.

\subsubsection*{Organization} We present our results in 3 sections. In Section~\ref{sec:local_search}, we give more background on the particular type of local search employed in our algorithm and show how to reduce the problem of finding a locally optimal solution to completing a partial cover of $P$ by using just $k$ additional squares. This is presented as our output sensitive algorithm, \ContinuousLocalSearch. In Section~\ref{sec:swap} we show how to complete the partial cover with \FinishCover, completing our proof of Theorem~\ref{thm:outputsens}. 

In Section~\ref{sec:estimation}, we show how to report a numerical estimate for the size of the minimum \SquareCover using our final algorithm \EstimateSquareCover.

\begin{restatable}[Estimation Algorithm]{theorem}{inputsens}
\label{thm:inputsens}
    A $(1+\epsilon)$-approximation for \SquareCoverEstimation can be computed in $O_\epsilon\left(n^{O(\frac{1}{\epsilon^2})}\right)$ time.
\end{restatable}

Along the way, we are able to show an algorithm which finds an explicit feasible solution that can be used as a starting point by \ContinuousLocalSearch, which allows our algorithm to be self-contained and not rely on prior folklore results:

\begin{restatable}[Feasible Solution Algorithm]{corollary}{feasible}\label{cor:feasible_solution_alg}
    A feasible \SquareCover solution can be found in $O(n^2\cdot  \OPT)$ time.
\end{restatable}
\section{Preliminaries}
We use several conventions in the exposition of our results that we note here for clarity. We represent an orthogonal polygon $P$ using its vertices. This means that we represent the components of $\partial P$ as a collection of lists of vertices. Depending on the model of computation, these vertices can either be represented as a tuple of arbitrary real numbers or as a tuple of fixed-precision rational numbers. 

If we assume that our computer can hold arbitrary precision real numbers, then we are typically in what is known as the \EMPH{real-RAM} model. This model has several limitations: the floor function is typically disallowed (as allowing implies polynomial time algorithms for P-SPACE complete problems \cite{Floor_PSPACE}) and linear programming is not known to have a polynomial time algorithm. These problems are slightly problematic for our method, but we have two work-arounds. To avoid explicitly solving LP instances, we instead show it suffices to consider a small set of sufficient solutions that can be brute-force checked. For floors, we acknowledge that for any real $r \in [0,\frac{1}{\epsilon}]$, we can perform $\frac{1}{\epsilon}$ comparisons to evaluate $\lfloor r \rfloor$, and for $r > \frac{1}{\epsilon}$, $r$ itself is a $(1+\epsilon)$ approximation for $\lfloor r \rfloor$. This is only relevant in Section~\ref{sec:estimation}, where we add floors of computed values to estimate the number of squares used so far.

If we assume that our computer can hold fixed-precision rational numbers, then we are in the \EMPH{bit-level RAM} model, and assume that for an integer of size $N$, we need $\log (N)$ space. In this model, floors are permitted and none of the above considerations are required. Our results apply in both the \emph{bit level-RAM} and \emph{real-RAM} models, up to logarithmic factors.

We denote a set system as a tuple $(U, \R)$ where $U$ is the universe of elements and $\R$ is a collection of subsets of $2^{U}$. This allows us to phrase \SquareCover as a set cover instance over the set system with universe $P$ and the set of all squares $S$ such that $S \subset P$.

We denote the height of a rectangle $R$ with $h(R)$ and the width with $w(R)$. We denote the aspect ratio, or width-to-height ratio, of $R$ with $\alpha(R) = w(R) / h(R)$. In our local swap routine, we will need to enforce that $\alpha(S) = 1$ for all of the regions we use to cover $P$, but otherwise treat the squares as rectangles. 

We use $O_\epsilon ( f(n))$ to represent that there is some positive increasing function $g(\cdot)$ such that the quantity in question has size $O(g(\frac{1}{\epsilon}) \cdot f(n)) $.

\section{Continuous Local Search Framework}\label{sec:local_search}

Local search is a common algorithmic technique used for many optimization problems where, instead of constructing a single near-optimal solution, a feasible solution is iteratively improved until an approximation factor can be guaranteed. The notion of local optimality that we refer to here is the notion of \emph{k-local optimality}. A \EMPH{k-local optimal} solution $\S$ to a set cover problem is one where it is impossible to remove $k+1$ sets from $\S$ and replace them with $k$ sets while maintaining coverage of the universe $U$. We refer to this operation as a \EMPH{k-local swap}. Finding a \emph{$k$-local optimal} can be done by performing any series of \emph{k-local swaps} until there is no \emph{k-local swap} available. 

When the set system $(U,\R)$ is finite, the \emph{k-local swap} procedure can be performed in $O\left(|\R|^{O(k)} |U| \right)$ time by na\"ively checking whether the removal of any $k+1$ sets ($\binom{|\S|}{k+1}$ total) from the current feasible solution $\S$ can be replaced by any $k$ sets ($\binom{|\R|}{k} $ total). Furthermore, the entire local search algorithm can be na\"ively implemented in $O\left(|\R|^{O(k)} |U| \right)$ time since $\R$ is an initial feasible solution and there can be at most $|\R|$ \emph{k-local swaps} before the cardinality of the set cover drops to 0, which would be infeasible. 

However, in our case, neither $\R$ nor $U$ are finite, and thus this brute force algorithm is insufficient. We can however, still use elements of the basic framework to achieve a \emph{k-locally optimal} solution, which in the case of \SquareCover is near the global optimal.

\subsection{The general framework} We give explicit pseudocode for \ContinuousLocalSearch, and state it generally. We start by finding a feasible solution to the set cover instance on $(U,\R)$. Since $\R$ is infinite, we cannot simply take all of $\R$ to start, so we have to instead find a cover whose cardinality is a polynomial function of $n$ and $\OPT$. In the case of \SquareCover, we can use the folklore 2-factor approximation attributed to Bar-Yehuda. This method will not be safe for use in the estimation algorithm, so we provide a second, self-contained method in Section~\ref{sec:estimation} (Corollary~\ref{cor:feasible_solution_alg}).

After ensuring that we have a solution with cardinality that is polynomial in $n$ and $\OPT$, we can then guarantee that only a polynomial number of \emph{k-local swaps} are needed. For the general case, we attempt to remove all possible selections of $k+1$ sets and see if the resulting partial cover can be completed with $k$ sets using \FinishCover. We offload the responsibility of making sure that the new pieces form a cover of $P$ to the \FinishCover subroutine by having it return $\emptyset$ in the event of failure. We provide the specific completion procedure for \SquareCover in Section~\ref{sec:swap}.

It is important to note that we check for \emph{j-local swaps} for all $1 \leq j \leq k+1$, which is necessary in the case when $\OPT < k$. We denote this by iterating over all selections of cardinality $\leq k+1$ when performing removal.

\begin{lemma}\label{lma:cont_loc_search}
    For any set system $(U,\R)$ where a finite feasible solution $\S$ can be found in $g(n,k)$ time and \FinishCover runs in $f(n,k)$ time, \ContinuousLocalSearch runs in $g(n,k)+|\S|^{O(k)}\cdot f(n,k)$ time. 
\end{lemma}
\begin{proof}
    The first step is finding the feasible solution, hence the $g(n,k)$ term. The main loop runs at most $|\S|$ times, since that is a bound on the total number of swaps before the cardinality of the solution becomes 0, which is impossible for $U \neq \emptyset$. Within the main loop is the removal loop which attempts removals of $k+1$ sets. There are $\binom{|\S|}{ k+1}$ ways to do so. For each selection, we make a call to \FinishCover, hence the $|\S|^{O(k)} \cdot f(n,k)$ term.
\end{proof}

\subsection{Why does local search work for squares?}
So far we have discussed, at a high level, a procedure which can find a \emph{k-locally optimal} solution to \SquareCover, but it is not obvious why this is the case. This is where we use the result from \cite{NonpiercingPTAS}:

\begin{theorem}\cite{NonpiercingPTAS,ramanray}
    Given a set system $(U,\R)$ with the non-piercing property, any $k-$locally optimal set cover $\S'$ of $U$ must have cardinality at most  $\left(1+O\left(\frac{1}{\sqrt{k}}\right) \right) |\S|$ where $\S$ is an optimal set cover of $U$.
\end{theorem}

Their argument does not rely on $U$ being finite nor on $\R$ being finite, just on the fact that the feasible solution is finite and that for any two $S,S' \in \R$, the regions in $\mathbb{R}^2$ associated with $S$ and $S'$ are ``properly intersecting''. Specifically, this means (with slight abuse of notation) that $\partial S$ and $\partial S'$ intersect in finitely many places, as opposed to them containing a common stretch of boundary. This is not immediately true in our case, since it is often useful for squares to have touching boundaries to more efficiently cover the area.
However, we can still show that $|\S'| \leq \left(1+O\left(\frac{1}{\sqrt{k}}\right) \right) |\S|$ in the squares case by perturbing $\S \cup \S'$ into a properly non-piercing family:
\begin{figure}[ht]
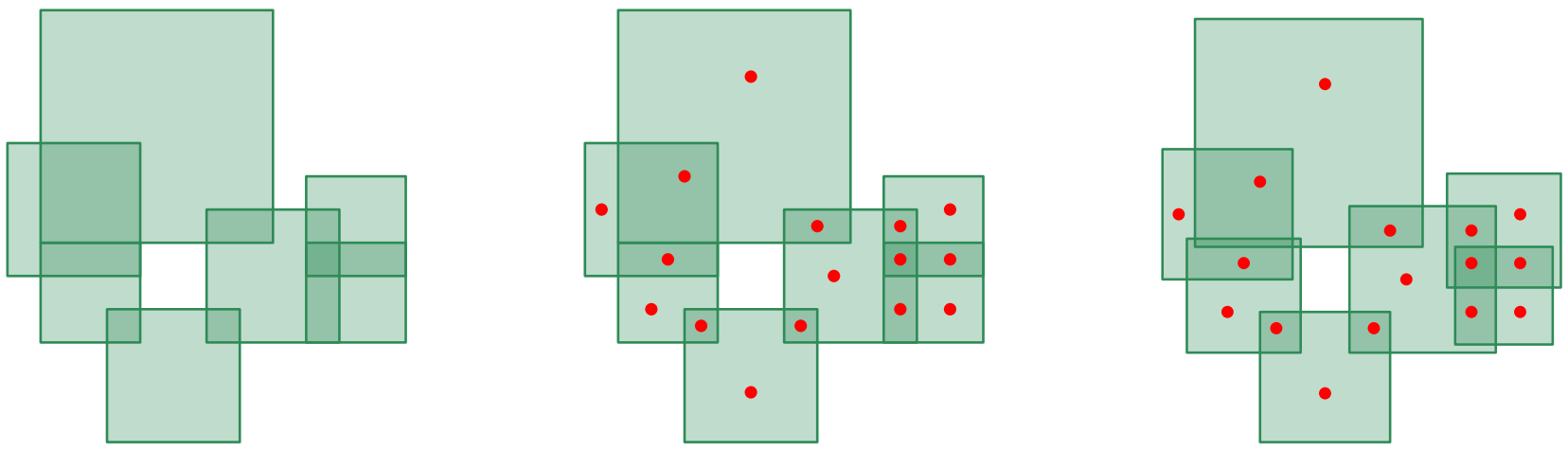

    \centering
    \includegraphics[width=0.2\linewidth,page=12]{sosa.pdf}
    \hspace{1cm}
    \includegraphics[width=0.2\linewidth,page=13]{sosa.pdf}
    \hspace{1cm}
    \includegraphics[width=0.2\linewidth,page=14]{sosa.pdf}
    \caption{An example set of squares undergoing the same transformation as used in the proof of Corollary~\ref{cor:local_opts_good}. Left: A cover of a polygon $P$. Middle: the set $Q_U$. Right: the modified $\tilde{\S}$.}
    \label{fig:perturb_local}
\end{figure}

Consider the arrangement induced by overlaying $\S \cup \S'$ on $P$. For every cell $c$ of the arrangement such that $c \subset P$\footnote{If the region to cover is $U \subset P$, take only cells in $U$. Treat dimension 1 or 2 cells as open sets.}, appoint a representative point $p_c \in c$ to get a point set $Q_U$. Slightly expand the radius of each square in $\S \cup \S'$ at different rates so that all intersections are proper and every set still covers the exact subsets in $Q_U$. We give an example of this for just one family of sets in Figure~\ref{fig:perturb_local}. We will use a tilde to denote the modified sets, hence the new family is $\tilde{\S} \cup \tilde{\S}'$. Note that $(Q_U, \S \cup \S')$ is an equivalent set system to $(Q_U, \tilde{\S} \cup \tilde{\S}')$, and $\tilde{\S}'$ is a \emph{k-local optimal} within the latter. Thus, $|\S'| = |\tilde{\S}'| \leq \left(1+O\left(\frac{1}{\sqrt{k}}\right) \right) |\tilde{\S}| = \left(1+O\left(\frac{1}{\sqrt{k}}\right) \right) |\S|$, which gives us the following:
    
\begin{corollary}\label{cor:local_opts_good}
    A $k-$locally optimal solution to \SquareCover yields a $\left(1+O\left(\frac{1}{\sqrt{k}}\right) \right)$-approximation for the optimal solution.
\end{corollary}

\section{Implementing the Completion Procedure}\label{sec:swap}

In this section, we describe how to implement \FinishCover, our version of the completion step for \ContinuousLocalSearch. To accomplish this, we will consider  solutions to a series of linear programming instances. The values returned for the variables in each linear program will define the \EMPH{edge coordinates} for a set of squares, as in the $x$-coordinates of the left and right sides, and the $y$-coordinates of the top and bottom sides. Ideally, these $k$ squares will cover the region left behind from removing the $k+1$ squares from the current feasible solution. 

Since we can quickly check whether the linear programming instance's solution indeed gives us a completion to the square cover, we will primarily be concerned with proving that if there does exist a completion, that one of these linear programming instances finds it.

For ease of reference, we will refer to each instance of the linear program as \PartialCoverLP. To be more in line with the general case, we will refer to the set of points that we are trying to cover as $U$ and the polygon from which the squares derive as $P$, even though these ideas coincide in this section.

\begin{figure}[ht]
    \centering
    \includegraphics[width=0.3\linewidth,page=1]{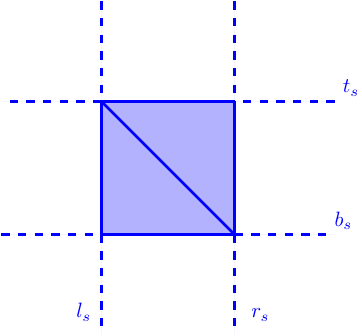}
    \caption{A given square $s$ with $l_s , r_s, t_s, $ and $b_s$ labeled.}
    \label{fig:lp_vars}
\end{figure}

For each potential square $s$ for the completion of $\S$ covering $U$, we will define 4 variables $l_s , r_s, t_s, $ and $b_s$, corresponding to the left, right, top, and bottom sides of $s$. We give an example in Figure~\ref{fig:lp_vars}.

 As input for constructing the instance, we are given \EMPH{$V$}, the set of all coordinates (both $x$ and $y$) of vertices of $P$ and $\S$ sorted by value, a function \EMPH{$\pi$} mapping each of the variables to an index corresponding to a value in $V$, and permutation $\sigma$ of the variables corresponding to vertical sides ($r_s,l_s$) and horizontal sides ($t_s,b_s$) respectively.

\begin{figure}[ht]
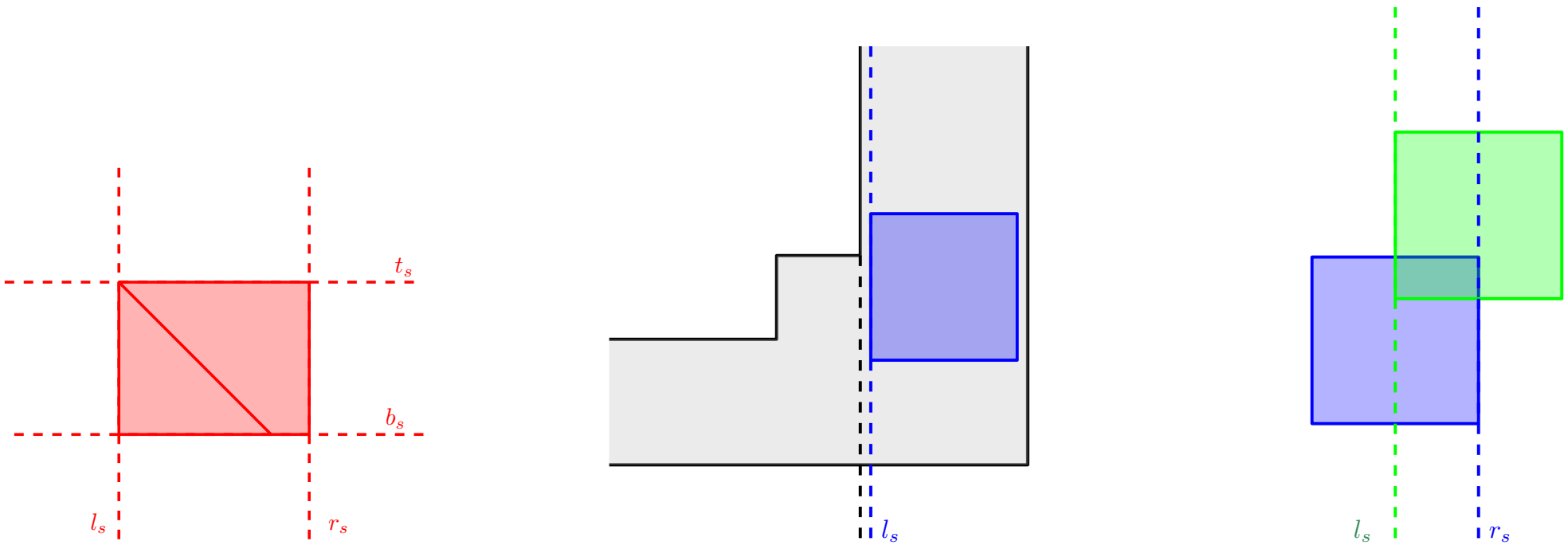

    \centering
    \includegraphics[width=0.25\linewidth,page=2]{sosa.pdf}\hspace{.1\linewidth}
    \includegraphics[width=0.25\linewidth,page=4]{sosa.pdf} \hspace{.15\linewidth}
    \includegraphics[width=0.15\linewidth,page=3]{sosa.pdf} 
    \caption{Left: A ``square'' that violates the \emph{aspect ratio constraint}, and is thus a rectangle. Middle: An example configuration with square $s$ where the absolute position of the $l_s$ is to the right of a vertex of $P$. Right: An example configuration with squares $s$ (green) and $s'$ (blue) where $l_s \leq r_{s'}$  }
    \label{fig:lp_constraints}
\end{figure}

We consider three types of constraints:
\begin{enumerate}
    \item \EMPH{Aspect ratio constraints} of the form $r_s - l_s = t_s - b_s$ for a given potential square $s$. This enforces that the region is a square instead of a rectangle. The aspect ratio constraints are what maintain that the regions are squares instead of rectangles. We give an example of a set of 4 coordinates violating this constraint in the left subfigure of Figure~\ref{fig:lp_constraints}.

    \item \EMPH{Absolute position constraints} of the form $z \geq c$ or $z \leq c$ where $z$ is a variable and $c$ is a constant. This defines where the square lies with relation to the polygon or previously placed squares. The absolute position constraints are indicated by the function $\pi$. When value $i$ has been mapped to value $j$, this indicates that the $i$th coordinate $z_i$ of the LP solution should lie between the $j$th and $j+1$th values in $V$. We use two constraints to accomplish this: $z_i \geq V[j]$ and $z_i \leq V[j+1]$. We give an example of the former constraint in the middle subfigure of Figure~\ref{fig:lp_constraints}.

    \item \EMPH{Relative position constraints} of the form $z \geq z'$, where $z$ and $z'$ are distinct variables. These define where a square lies in relation to other squares that are being used in the completion. The relative position constraints are indicated by the permutation $\sigma$. $\sigma$ indicates an ordering of the edge coordinates from the LP solution. We can implement this ordering by writing the set of constraints $z_{\sigma(i)} \leq z_{\sigma(i+1)}$ for all $i \in [2k-1]$. We give an example of this type of constraint in the right subfigure of  Figure~\ref{fig:lp_constraints}.
\end{enumerate}

After defining an LP-instance based on $\pi$ and $\sigma$, we can convert any solution $Z$ to a set of squares $\S'$.

\subsection{Converting to a set of squares}   For a given set of coordinate $Z$ we can convert to a set of squares by taking the coordinates in sets of 4. For a given $s$, we have coordinates $l_s, r_s, t_s, b_s$, which convert to square vertices: $(l_s, b_s), (r_s, b_s), (r_s, t_s), (l_s, t_s)$. Any $Z$ which abides by a set of constraints is guaranteed to be a set of squares. However, it is not guaranteed to be a square cover, which requires an explicit check against $U$.

Our algorithm considers all possible instances of \PartialCoverLP, reporting a valid cover if one is found, otherwise $\emptyset$. In this consideration, we check a canonical set of possible solutions. However, we need not actually construct the instance of \PartialCoverLP to do this, hence why it is not included in \FinishCover.
We can do this due to the special structure of some solutions described in Lemma~\ref{lma:linear_combs}. But first, we show that every valid completion abides by some set of constraints.

\begin{obs}\label{obs:covers_have_constraints}
    Any completion $\S'$ of a partial square cover $\S$ with $k$ additional squares must abide by the set of constraints within at least one instance of \PartialCoverLP. 
\end{obs}
\begin{proof}
    By definition of a square, $\S'$ must abide by all aspect ratio constraints. Since each $s \in \S'$ satisfies $s \subset P$, its left $l_s$ and right $r_s$ sides must lie between the $V[0]$ and $V[|V|-1]$. The same applies to $t_s$ and $b_s$. Therefore, each coordinate must abide by one assignment to $[|V|-1]$, and thus there is a valid $\pi$ associated with $\S'$. Similarly, since the coordinates are real numbers, they admit an ordering and thus the constraints corresponding to one permutation $\sigma$.
\end{proof}

Before extending Observation~\ref{obs:covers_have_constraints} to allow us to completely avoid explicitly solving any LP instances, we need the following observation regarding \EMPH{opposing sides} of squares, i.e. the sets $\{l_s, r_s\}$ or $\{t_s,b_s\}$.

\begin{obs}\label{obs:snapping_squares}
If there exists a completion $\S'$ of partial square cover $\S$ with $k$ additional squares, there exists a completion $\S''$ where each square $s$ has either both $r_s$ and $l_s$ are set to value in $V$ or both $t_s$ and $b_s$ are set to values in $V$. 
\end{obs}
\begin{proof}
    This follows directly from Lemma 1 of Bar Yehuda \cite{BarYehudaLinear}, but is more natural to quickly prove here. Consider a square $s$ in $\S'$ for which neither set of opposite sides lie flush with edges of $P$ (which is sufficient for edge coordinate membership in $V$). We will expand $s$, so we only add redundancy in the coverage and can apply the following to all $s \in \S'$ iteratively.

    \begin{figure}[ht]
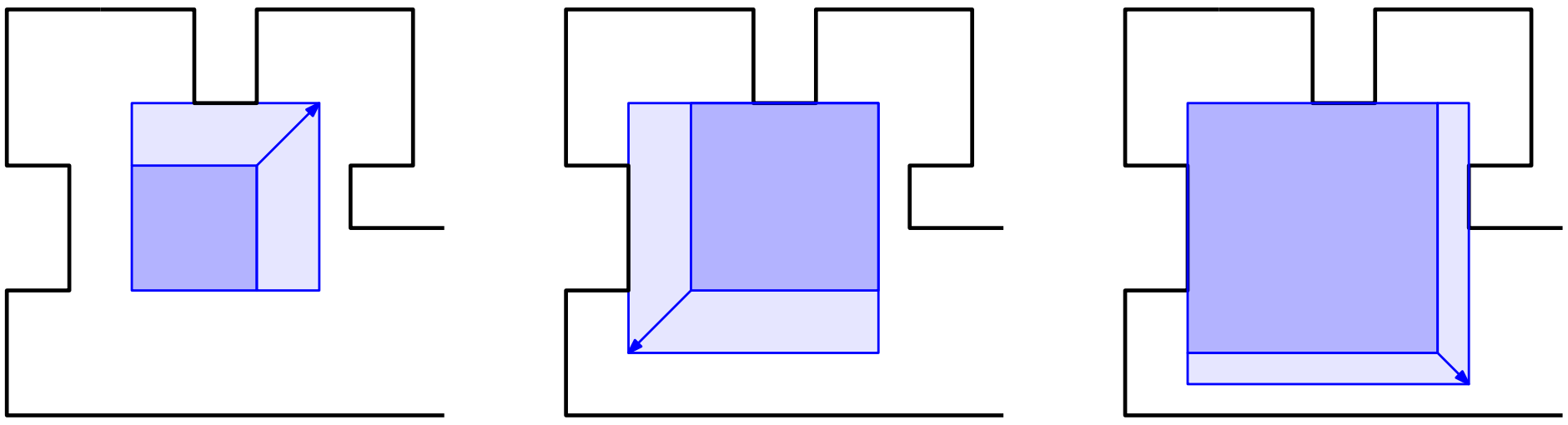

        \centering
        \includegraphics[width=0.25\linewidth,page=15]{sosa.pdf}
        \hspace{.05\linewidth}
        \includegraphics[width=0.25\linewidth,page=16]{sosa.pdf}
        \hspace{.05\linewidth}
        \includegraphics[width=0.25\linewidth,page=17]{sosa.pdf}
        \caption{Turning a square in $P$ into a maximal square with at least one pair of \emph{opposing sides} touching $\partial P$.}
        \label{fig:maximal_squares}
    \end{figure}
    
    Start by increasing $r_s$ and $t_s$ until 1 of them hits $\partial P$ (maintaining that $s$ is square). Then, begin decreasing $l_s$ and $b_s$ until one of them hits $\partial P$. At this point, either opposing sides have both hit $\partial P$, which satisfies our lemma immediately, or adjacent sides have. In the second case, assume $r_s$ and $b_s$ hit $\partial P$. We will increase $t_s$ and decrease $l_s$ until one of them hits $\partial P$. In either case, we will get opposing sides touching $\partial P$ and thus, by orthogonality of $P$, we satisfy the lemma in both cases.
\end{proof}

Using Observations~\ref{obs:covers_have_constraints} and \ref{obs:snapping_squares}, we will show if there exists a feasible completion of $\S$, then there exists a modified solution which is an extremal solution of \PartialCoverLP. This argument allows us to guess all extremal solutions in $O_k(1)$ time. We prefer this to the LP solver approach in \cite{Aamand_covering_2026} due to the lack of polynomial time algorithm for LP in the real-RAM, and the existence some strange edge cases when adapting the proof that either all or none of the LP solutions will work. Instead, we use the LP constraints as a tool to argue that there is a small family of values to test for the completions to deterimine if one exists. To do so, we define the notion of \emph{fixed coordinates}.

For our problem, we say a coordinate $z$ is \EMPH{fixed} if:

\begin{enumerate}
    \item $z$'s value belongs to $V$.
    \item $z = a$ where $a$ is a \emph{fixed} coordinate.
    \item $z = a -b +c$ where $a,b$ and $c$ are \emph{fixed} coordinates from $z$'s \emph{aspect ratio constraint}.
\end{enumerate}

We will refer to the condition for which a value is fixed by number. 

\begin{restatable}[Critical Position Lemma]{lemma}{linearCombs}\label{lma:linear_combs}
    If there exists a completion $\S'$ of a partial square cover $\S$ with $k$ additional squares, then there exists a completion $\S''$ where all coordinates are fixed.
\end{restatable}
\begin{proof}[Sketch of Proof]
    We give the full proof of this lemma in Section~\ref{sec:missing_proof}.

    At a high level, we will continuously increase the coordinates of squares until the inequality constraints are equalities. For example, if we increase coordinate $z$ while maintaining $z'$ constant, we are guaranteed that $z \leq z'$ will eventually get to a point where $z = z'$. At this point, we will maintain that the coordinates are equal for the remainder of the execution by increasing $z'$ in tandem with $z$, as in Figure~\ref{fig:critical_position_lemma}.

    \begin{figure}[ht]
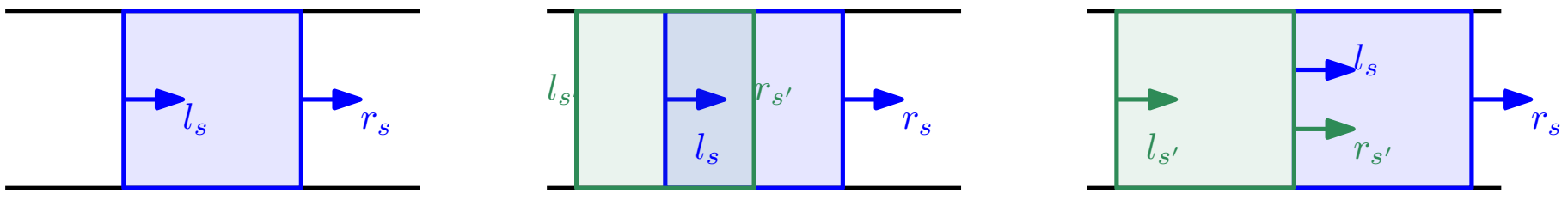

        \centering
        \includegraphics[height=0.1\linewidth,page=20]{sosa.pdf}
        \hspace{.05\linewidth}
        \includegraphics[height=0.1\linewidth,page=21]{sosa.pdf}
        \hspace{.05\linewidth}
        \includegraphics[height=0.1\linewidth,page=22]{sosa.pdf}
        \caption{Left: an example where since we increase $r_s$, we must increase $l_s$. Middle: an example with relative position constraint $l_s \leq l_{s'}$ Right: $l_s \leq l_{s'}$ becomes tight, and thus all 4 labeled edge coordinates now increase.}
        \label{fig:critical_position_lemma}
    \end{figure}

    We will use this for all equality constraints, so when we increase $r_s$, we must also modify one of $l_s,t_s,b_s$ to maintain the aspect ratio constraint. Na\"{i}vely, this could mean that we increase some variables while decreasing others, but we use Observation~\ref{obs:snapping_squares} to argue that if we are increasing $r_s$, then $t_s$ and $b_s$ are touching $\partial P$. This means either we can increase $l_s$ or $r_s$ is already fixed by condition 3. Since every changing variable changes at the same rate in the same direction and once a variable begins changing it continues to change until we hit a value in $V$, we are guaranteed to eventually hit a value in $V$ for one changing variable. By the definition of fixed and the relationships established between changing variables, once a single changing variable takes on a value in $V$, all other changing variables are then fixed.
\end{proof}

Lemma~\ref{lma:linear_combs} allows us to iterate over all possible recursion structures for fixed coordinates, of which there are few.

\begin{restatable}{obs}{recursionStructureCount}\label{obs:recursion_structure_count}
    There are at most $2^{O(k \log k)}$ recursion structures.
\end{restatable}

We provide the proof in Section~\ref{sec:missing_proof}.

This method sidesteps two complexity issues that arise from using iterated linear programs in the bit level-RAM model and solving linear programs efficiently in the real-RAM model. Instead, we ensure that the coordinates at iteration $i$ can be represented as a (signed) sum of $k$ coordinates from iteration $i-1$. Therefore, the complexity of a coordinate grows singly exponentially, i.e. $k^i$ at iteration $i$. These operations are constant in the real-RAM and only takes $i \log k$ space in the bit level-RAM.

We give pseudocode for this streamlined completion process in \FinishCover, in Section~\ref{sec:missing_proof} of the appendix.

\begin{theorem}\label{thm:local_swap}
    \FinishCover finds a completion $\S'$ of partial square cover $\S$ using $k$ additional squares in $(|\S|nk^{\log k})^{O(k)}$ time.
\end{theorem}
\begin{proof}
    \FinishCover iterates over all possible fixed coordinate recursion structures and assignments of the condition 1 fixed coordinates (degree 0 nodes) to values in $V$. It is sufficient to find a completion that takes on these values by Lemma~\ref{lma:linear_combs}. It remains to show that the algorithm runs efficiently.

    Calculating $V$ takes only $O((n + |\S|) \log (n+|\S|))$ time, and $|V| = O(n+|\S|)$. The remainder of the algorithm is a procedure that is repeated for all fixed coordinate recursion structures and assignments of condition 1 fixed coordinates to values in $V$. 
    
    The number of recursion structures is at most $2^{O(k \log k)}$ by Observation~\ref{obs:recursion_structure_count}. Given a recursion structure, there is at most $k$ variables of condition 1, which means there is at most $|V|^{4k}$ ways to make these assignments. This means there is at most $2^{k \log k} \cdot (n+|\S|)^{4k}$ iterations of the loop. 
    
    Given the recursion structure and the assignments for the out-degree 0 nodes, computing $Z$ can be done in $O(k)$ time using DFS. Checking that $Z$ yields a valid set of squares also takes $O(k)$ time. Finally, checking that $\S \cup \S'$ yields a valid square cover takes $\text{poly}(n + |\S| + k)$ time. All together, this is $(|\S|nk^{\log k})^{O(k)}$ time total.
\end{proof}

We can now prove Theorem~\ref{thm:outputsens}.

\outputsens*
\begin{proof}
    The required algorithm is \ContinuousLocalSearch. By Corollary~\ref{cor:local_opts_good}, we know that the resulting $k$-local optimal from \ContinuousLocalSearch is  a $(1+O(\frac{1}{\sqrt{k}}))$-approximation for the optimal solution to \SquareCover, so it suffices to set $k$ an appropriate value $\in \Theta(\frac{1}{\epsilon^2})$.

    It remains to show the runtime bound.   To find the initial feasible solution $\S$, we can use the Bar-Yehuda folklore algorithm or our algorithm in Section~\ref{sec:estimation} (Corollary~\ref{cor:feasible_solution_alg}). Both run well within $O(\frac{n^2}{\epsilon} + \OPT)$ in the worst case.
    By Theorem~\ref{thm:local_swap}, we know that \FinishCover runs in $(|\OPT|n \cdot \frac{1}{\epsilon^2}^{\log\frac{1}{\epsilon}})^{O(\frac{1}{\epsilon^2})}$ time. 

    By Lemma~\ref{lma:cont_loc_search}, the total runtime is $O_\epsilon( (n + \OPT)^{O(\frac{1}{\epsilon^2})})$ for \ContinuousLocalSearch.
\end{proof}

\subsection{Estimation}

So far, we have given an algorithm which finds an explicit solution to \SquareCover with approximation factor $(1+\epsilon)$. However, this algorithm has a runtime dependence on $\OPT$, which is less than desirable for cases when $\OPT$ is much larger than $n$. If this is the case, it is often more desirable for us to be able to report a numerical estimate, or a solution to \EstimateSquareCover.

        We give the full details of how to apply \ContinuousLocalSearch to get an efficient algorithm for \EstimateSquareCover in Section~\ref{sec:estimation}. We provide a high level intuition of the method here. To begin, we identify a set of \emph{wide regions}, where the number of squares needed to cover is large but predictable. These regions are rectangles in $P$ that require more than $\frac{1}{\epsilon}$ squares to cover. 
        
\begin{figure}[ht]
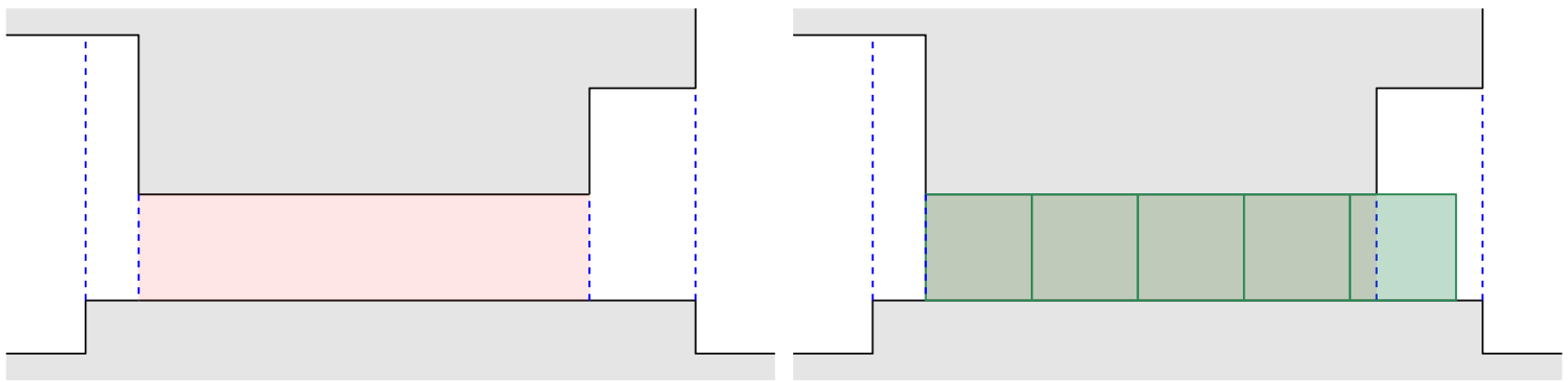

    \centering
    \includegraphics[width=0.4\linewidth,page=18]{sosa.pdf}
        \includegraphics[width=0.4\linewidth,page=19]{sosa.pdf}
    \caption{Left: A wide region $R$ in $P$ for $\epsilon=\frac{1}{4}$. Note that the sides of $R$ that are in $\partial P$ are long. Right: A greedy cover of $R$.}
    \label{fig:wide_regions_cover_summary}
\end{figure}

        We identify these regions using a \emph{trapezoidalization} of $P$. Each rectangle $R$ in the trapezoidalization contains 2 sides which are in $\partial P$ and 2 sides which are chords. If the 2 sides which are in $\partial P$ are longer, then we can use squares that have the same height as $R$ to cover $R$. If the ratio is greater than $\frac{1}{\epsilon}$, then greedily covering $R$ is actually pretty efficient, so this is our condition for removing $R$ and treating it separately. We give an example of a wide region in Figure~\ref{fig:wide_regions_cover_summary}.
        
    For the non-wide regions, we instead charge the squares in our initial cover to $n$. In total, we wind up using $O(\frac{n^2}{\epsilon})$ squares for the initial cover of $P$. This may be wildly larger than the parts of $\OPT$ that lie outside of wide regions, but we are guaranteed that the solution is feasible. From here, we apply \ContinuousLocalSearch to whittle the solution down to something which is within a $(1+\epsilon)$ factor of $\OPT$. 

    Treat these processes for covering the wide regions and the remainder of $P$ as separate tasks. We then get an algorithm which satisfies the conditions for Theorem~\ref{thm:inputsens}. 

\inputsens*
\begin{proof}[Proof Sketch]
    We give the full proof at the end of Section~\ref{sec:estimation}. We just give an intuition here.
    
    We identify the wide regions in $O(n)$ time. Computing an estimate for the number of squares needed to cover each wide region can be done in $O(1)$ time. We then take $O(n^2/\epsilon)$ time to find a feasible cover of the rest, as in Lemma~\ref{lma:feasible_solution}. \ContinuousLocalSearch performs at most $O(\frac{n^2}{\epsilon})$ local swaps, each of which takes $O_\epsilon(n^{O(\frac{1}{\epsilon^2})})$ time. Thus the total runtime is $O_\epsilon(n^{O(\frac{1}{\epsilon^2})})$.

    The separation of the wide regions and the remainder of $P$ can be charged to the wide regions, since each wide region requires at least $\frac{1}{\epsilon}$ squares to cover, and thus double covering the ends can at worst use 2 extra squares, so we can charge these to the portion of $\OPT$ intersecting the wide region, losing only a $2\epsilon$ fraction. Overall, this leads to a $(1+O(\epsilon))$ approximation, which can be corrected to $(1+\epsilon)$ by scaling down $\epsilon$ appropriately.    
\end{proof}

\section{Conclusion}

We present the first PTAS for \SquareCover and \SquareCoverEstimation. Our algorithm is based on \ContinuousLocalSearch and uses a much simpler completion procedure than that used in \cite{Aamand_covering_2026}. The result is a simple algorithm that resolves the complexity of approximating a classic polygon covering problem. 

An interesting open problem is whether the technique will also work for 3 dimensions, i.e. covering orthogonal polyhedral domains with cubes, as well as analogues in even higher dimensions. The local swap operation can still be  implemented, but existing separator results on fat objects such as those used in Har-Peled and Quanrud \cite{HarPeled2017} do not work immediately. Their separators require that the input set is \emph{shallow}, i.e. that each point is contained in $O(1)$ sets. Thus, it is not obvious that $k$-local optimal solutions are nearly global optimal solutions. When instead of covering a continuous region, the set system is a discrete set of points and a discrete set of cubes, the set cover problem is APX-hard due to Chan and Grant \cite{ChanGrant2014}. Thus, an approximation for the 3D case would need to more heavily employ the specific structure of using squares that lie within a polyhedral domain.

Another natural direction is an improvement on the runtime. Marx showed the problem to be W[1]-hard \cite{Marx2005} when given a discrete set of points and a discrete set of squares, so while this rules out the existence of an EPTAS for the discrete problem, it does not rule out the specific case of covering a polygon. There also may be more efficient ways to find a $k$-swap than na\"{i}vely checking for all removals before completing the completion procedure. We would need to improve the runtimes of both these steps to achieve EPTAS, since both components have runtimes of $n^{O(\frac{1}{\epsilon^2})}$.

The approach presented here was optimized for the simplest explanation, but there are several immediate areas for runtime improvement. For the constrained program, we can reduce the number of variables used to represent each square from 4 down to 3 by encoding the square size directly instead of making use of the \emph{aspect ratio constraint}. This would also reduce the number of constraints in the linear program, which would reduce the number of recursion structures that you would need to test, and thus improve the dependence on $\frac{1}{\epsilon}$.

\bibliography{bib}
\appendix

\section*{AI Statement}
No AI was used in the initial development of this paper. We used Google Deep Review for proofreading, which found a few ambiguities and important typos in the proofs which have now been clarified/fixed.

\section{Pseudocode}
We provide pseudocode for the algorithms mentioned above in the abstract.
\begin{algorithm}[ht]
\caption{\ContinuousLocalSearch}\label{alg:continuous_local_search}
\begin{algorithmic}[1]
\item[] \textbf{Input:} An infinite set of elements $U$ and an infinite family $\R$ of sets over $U$ parameter $k$.
\item[]  \textbf{Output:} A $1+O(\frac{1}{\sqrt{k}})$ approximation for Set Cover.
\State Compute a \emph{finite, feasible} solution $\S$ to Set Cover.
\While{$|\S| > 0$}
    \State $\S'' \gets \emptyset$
    \For{$R \subset \S$ such that $1 \leq |R| \leq k+1$ }
        \State $\S' \gets \S \setminus R$
        \State $\S'' \gets \FinishCover(U, \R, \S', |R|-1)$
        \If{$\S'' \neq \emptyset$}
            \State \textbf{break}
        \EndIf
    \EndFor
    \If{$\S'' \neq \emptyset$}
        \State $\S \gets \S''$
    \EndIf
    \textbf{else break}
\EndWhile
\State \Return $\S$

\end{algorithmic}
\end{algorithm}

\begin{algorithm}[ht]
\caption{\FinishCover}\label{alg:finish_cover}
\begin{algorithmic}[1]
\item[] \textbf{Input:} A set of points to cover $U$ in an orthogonal polygon with holes $P$, An implicit representation of the valid squares ($P$), a partial square cover $\S$ of $P$, and a parameter $k$.
\item[] \textbf{Output:} A complete square cover of $U$ within $P$ using at most $k$ additional pieces if one exists, otherwise $\emptyset$.

\State $V \gets $ $\{ z | z$ is an $x-$ or $y-$ coordinate value of vertex of $P$ or a square in $\S$\}

\For {labeled DAGs $G$ on $4k$ nodes with out-degree 0,1 or 3}
    \For {assignments $\tau$ of coordinates from $V$ to out-degree 0 nodes of $G$}
        \State Compute $Z$ using $G$ as the recursion structure for fixed coordinates and $\tau$ assignments for the out-degree zero nodes (case 1 of \emph{fixed} definition).
        \State Convert $Z$ to a set of squares $\S'$.
    \If {$\S \cup \S'$ yields a valid cover of $U$}
        \State \Return $\S \cup \S'$
        \EndIf

    \EndFor
    
\EndFor
\State \Return $\emptyset$

\end{algorithmic}
\end{algorithm}

\section{Missing proofs}\label{sec:missing_proof}
\linearCombs*

\begin{proof}[Proof of Lemma~\ref{lma:linear_combs}]
    Consider a completion $\S'$. Without loss of generality, we can assume that $\S'$ satisfies the properties of Observation~\ref{obs:snapping_squares}.
    
    Consider using Observation~\ref{obs:covers_have_constraints} to derive  a set of constraints $C$ from a $\PartialCoverLP(V,\pi, \sigma)$ instance, which we call $I$. Let $Z$ be the coordinates from a solution to $I$. Through abuse of notation, we will consider this a set of variables, organized as a vector. We let $A$ be the subset of coordinates that we have fixed, which at the start are all those which are already at values in $V$. Our goal will be to transfer coordinates from $Z \setminus A$ to $A$ when they become fixed. If all $Z$ can be transferred in this way, then the lemma clearly holds.

    Consider taking a coordinate $r_s \in Z\setminus A$ and increasing its value continuously. We will assume that, for the remainder of the argument, we maintain that all constraints in $C$ are satisfied throughout.
    
    Since $\S'$ is a valid completion $r_s$ would first need to increase past a value in $V$ before the right edge of $s$ crosses outside of $P$, hence continuous increasing does not invalidate the cover until an \emph{absolute position constraint} from $C$ is violated.

    The other way to invalidate a cover through continuous increasing is by leaving a point in $P$ uncovered. If $r_s$ is continuously increased (or $l_s$ decreased), then there is no invalidation since increasing $r_s$ (in isolation) only adds more points to $s$. If $r_s$ is instead continuously decreased (or $l_s$ increased), then leaving a point in $P$ uncovered can only occur if the right side of $s$ passes through the left side of another square $s'$, which invalidates the relative position constraint $r_s \geq l_s$. Therefore, by respecting $C$, we maintain that the modified completion is a valid cover of $P$.

    However, we cannot move $r_s$ in an isolated fashion, since this would violate the \emph{aspect ratio constraint} of $s$. Therefore, our continuous modification will start by selecting one of $l_s, t_s, $ or $b_s$ to move in tandem.

    If all of $l_s, t_s, b_s$ are in $A$, then we are done, as $r_s = t_s - b_s + l_s$ and is thus fixed without need for continuous increasing. Otherwise, at least one of the three is in $Z \setminus A$ and will be moved continuously with $r_s$. By Observation~\ref{obs:snapping_squares}, this must be $l_s$.
    
    Intuitively, the requisite rate of change can be found by differentiating each side to get $\frac{dr_s}{dt} = \frac{dt_s}{dt} - \frac{db_s}{dt} + \frac{dl_s}{dt}$. It's clear that if we hold $t_s$ and $b_s$, i.e. set the derivatives to 0, we get that $\frac{dr_s}{dt} = \frac{dl_s}{dt}$. In other words, if we are increasing $r_s$ continuously, then we increase $l_s$ continuously at the same rate. Note, $t$ here is representing time, not to be confused with the top side coordinate $t_s$.

    Let us define a vector $\frac{dZ}{dt}$ containing the rates of changes of each variable. If we set $\frac{dr_s}{dt} \gets 1$ and $\frac{dl_s}{dt} \gets \frac{dr_s}{dt} = 1$,  we have 2 coordinates set to 1, and we set the remaining to 0. Since all values in $V$ are finite and each coordinate of $\frac{dZ}{dt}$ is a constant vector, if $Z \setminus A \neq \emptyset$ then there must exist an $x > 0$ such that vector $Z + \int_0^x \frac{dZ}{dt} dt$ takes on a set of values for which at least 1 additional \emph{absolute position constraint} in $C$ is tight i.e. $z = c$. Therefore, consider the smallest $x'$ where either an additional \emph{absolute position constraint} is tight ($z = c$) or an additional \emph{relative position constraint} is tight ($z = z'$).

    If it is a \emph{relative position constraint} that becomes tight, then we will apply a modification to $\frac{dZ}{dt}$. In particular, we differentiate the now equal constraint, hence $\frac{dz}{dt} = \frac{dz'}{dt}$. Importantly, we know that exactly one of $z$ and $z'$ had derivative 1 and the other 0, since otherwise their difference would not have changed and the constraint would not have just become tight. Let $z'$ be the variable that had $\frac{dz'}{dt} = 0$. We now set $\frac{dz'}{dt} \gets 1$, assuming $z'$ is not already fixed. We also have to set the derivative of the opposing side of $z'$ in the \emph{aspect ratio constraint}. If the opposing side is fixed, then by Observation~\ref{obs:snapping_squares}, $z'$ is already at a fixed value (condition 3). This then implies that $z$ is also a fixed value (condition 2) and so on for all other variables $w$ with $\frac{dw}{dt} = 1$ by the recursive definition of fixed. Set all such derivatives back down to 0 as these values are now fixed. Otherwise, we set the opposing side's derivative to 1 and continue.

    If it is an \emph{absolute position constraint} that becomes tight, then we simply set $z \gets c$. Since $c \in V$ this means that $z$ is now fixed. By the recursive definition of fixed, this implies that all $w$ with $\frac{dw}{dt}=1$ are also now fixed. Since there is some maximum value in $V$, we know that we must land in the absolute position constraint case by time $x$. Therefore, $z$ must be set to a fixed position by the end of this iteration. 

    In the terminating condition in both cases, we add all $w \in Z \setminus A$ with $\frac{dw}{dt}=1$ to $A$. We can repeat this process until $Z = A$, which terminates after at most $|Z|$ iterations. Therefore, after $|Z|$ iterations, we are guaranteed that all variables in $Z$ are fixed.
\end{proof}

\recursionStructureCount*
\begin{proof}[Proof of Observation~\ref{obs:recursion_structure_count}]
    A particular recursion structure can be described using a labeled directed acyclic graph (DAG) with nodes of out-degree 0, 1, or 3. The out-degree 0 nodes $z$ correspond to coordinates that are fixed by condition 1, i.e. $z$ belongs to $V$. The out-degree 1 nodes $z$ correspond to coordinates that are fixed by condition 2, with $z$'s outward arc pointing to whichever fixed coordinate they depend on $a$. The out-degree 3 nodes $z$ correspond to coordinates that are fixed by condition 3, i.e. they depend on 3 fixed coordinates via their \emph{aspect ratio constraint}. Note that if the $r_s$ node has out-degree 3, then $r_s$ must specifically be connected to the nodes corresponding to $t_s, b_s, $ and $l_s$ (and symmetrically for the other 3 types). To be exhaustive, we can check all (labeled) DAGs with out-degrees in $\{0,1,3\}$ and keep only those that are valid. This naively enumerates to $O(3^{4k} \cdot ((4k)^3)^{4k})= 2^{O(k \log k)}$ recursion structures in the worst case.
\end{proof}

\section{Estimation}\label{sec:estimation}

Now that we have shown how to find an explicit square cover, we can extend these techniques to an algorithm for \SquareCoverEstimation with no runtime dependence on $\OPT$. To start, we will make a distinction between the \emph{allowed region} of $P$ and the \emph{responsibility region} of $P$. In polygon covering, these regions typically coincide, but for the purposes of this section we will treat them as distinct regions. 

The \EMPH{responsibility region} for a geometric set cover problem is the set of elements that must be covered by sets, or $U$. The \EMPH{allowed region} $A$ is a subset of $\mathbb{R}^2$ that all sets $S$ of the family $\R$ must satisfy $S \subset A$.  This distinction is important in estimation since there are rectangular regions of $P$ that we don't wish to estimate with the explicit algorithm. For those regions, we would like to remove them from \emph{responsibility} after making a numerical estimate. Without the distinction, we would be \emph{disallowing} the use of squares that contain points outside of the \emph{responsibility region} when covering the rest of $P$.

\begin{figure}[ht]
    \centering
\includegraphics[width=0.5\linewidth,page=8]{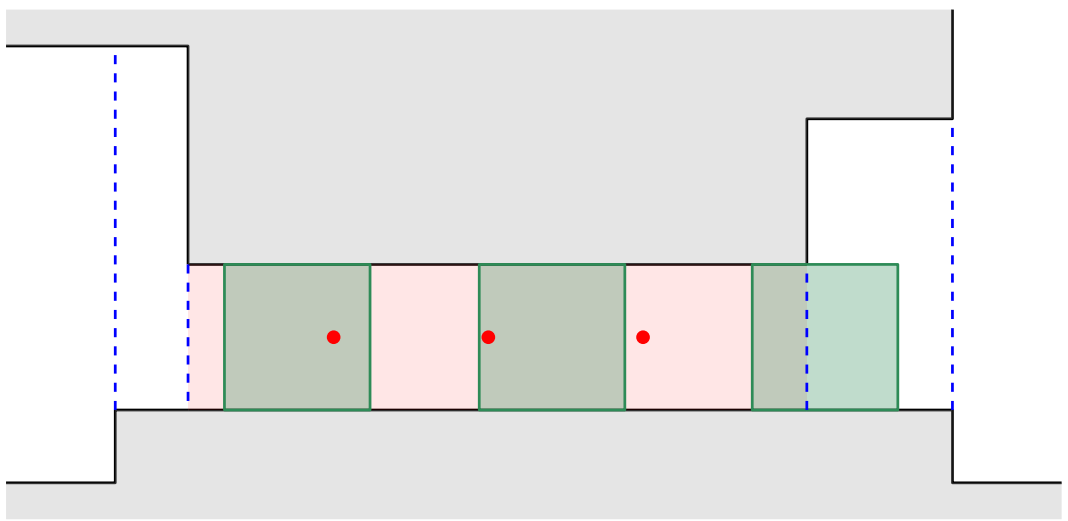}
    \caption{A set of witness points (in red) that must be covered with squares inside of rectangle $R$. Note that no square can cover more than 1 witness, and no square from outside can cover any witnesses. }
    \label{fig:witnesses}
\end{figure}

To cover the wide rectangular regions before they are removed from the \emph{responsibility region} of $P$, we first need to assess which regions will require many pieces to cover them. We start by performing a \EMPH{vertical trapezoidalizaiton}, which uses all vertical edge extensions to partition $P$ into rectangular regions with the guarantee that the top and bottom of each rectangle $R$ are both in $\partial P$. If any $R$ has aspect ratio greater than a threshold $3$, then we know the following:

\begin{obs}\label{obs:witnesses}
    For any \SquareCover solution and any rectangle $R$ from a vertical trapezoidalization of $P$ with $\alpha(R) > 3$ must be covered using at least $\lceil \alpha(R) \rceil -3 $ squares from inside of $R$.
\end{obs}
\begin{proof}
    Since both the top and bottom sides of $R$ are in $\partial P$, any square covering a point in $R$ must have height at most $h(R)$. Since we have aspect ratio $> 3$, we know $w(R) > h(R)$. This means that we can place points at distances just barely more than $h(R)$ horizontally apart and have a set of witnesses that need separate squares to cover. We give an example in Figure~\ref{fig:witnesses}.
    
    Place the first point exactly $h(R)$ away from the left side of $R$. This point can only be covered by squares inside of $R$ since $\alpha(R) > 3$. Continue placing them (just barely more than) $h(R)$ apart until reaching a distance between $h(R)$ and $2h(R)$ away from the other side. In total we have placed at least $\lceil \alpha(R) \rceil -3$ points, and each must be covered by a distinct square, and each such square must lie entirely within $R$. 
\end{proof}

On the otherside, we have an observation providing an upperbound on the number of squares needed to cover a rectangle:

\begin{obs}\label{obs:aspect_ratio_cover}
    Any rectangle $R \subset P$ can be covered with $\max (\lceil \alpha(R) \rceil, \lceil \alpha(R)^{-1} \rceil) $ squares.
\end{obs}
\begin{proof}
    Assume that $\alpha(R) \geq 1$ and thus we are in the case that $\lceil \alpha(R) \rceil$ is the goal cover. This means that the height is less than the width. Simply greedily cover $R$ from left to right with squares of height $h(R)$. All these squares are subsets of $R$, and thus must be subsets of $P$.
\end{proof}

\begin{figure}[ht]
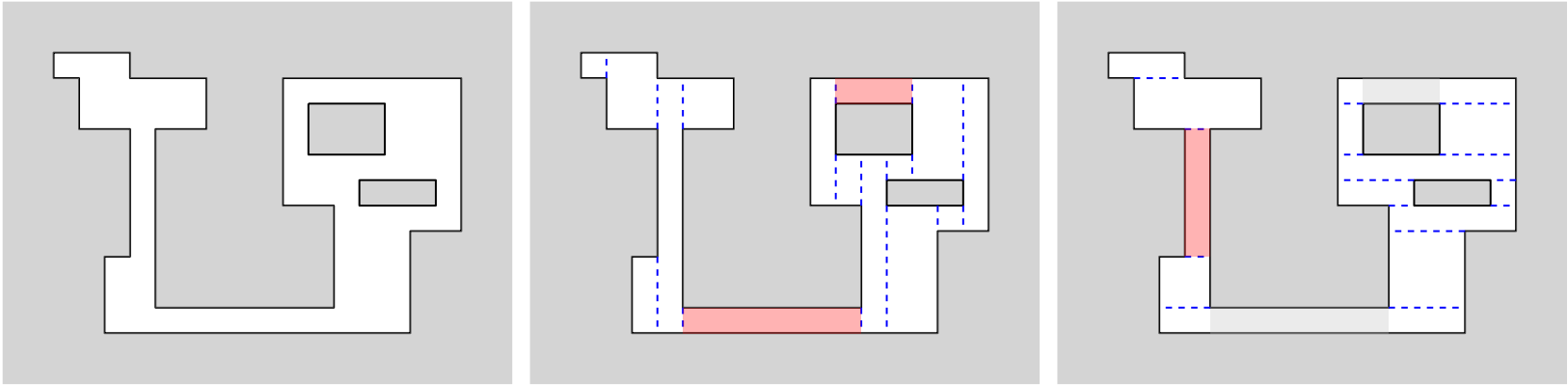

    \centering
    \includegraphics[width=0.25\linewidth,page=5]{sosa.pdf}
    \includegraphics[width=0.25\linewidth,page=6]{sosa.pdf}
    \includegraphics[width=0.25\linewidth,page=7]{sosa.pdf}
    \caption{Left: An orthogonal polygon $P$ with holes. Middle: $P$ after removing the \emph{wide} regions (in red) from \emph{responsibility}. Right: $P$ after removing the \emph{tall} regions (in red) from \emph{responsibility}.  }
    \label{fig:sparse_regions}
\end{figure}

These observations allow us to define our first operation for \EstimateSquareCover. We start by removing the rectangles with large aspect ratio of the \emph{vertical trapezoidalization} of $P$ from the \emph{responsibility region}. Our threshold for $\alpha(R)$ will be $\frac{1}{\epsilon}$, allowing us to say that covering each wide trapezoidalization rectangle na\"ively only costs at most 3 squares per $1/\epsilon$ squares of \OPT. We repeat the symmetric approach for the \emph{horizontal trapezoidalization}. We give an example in Figure~\ref{fig:sparse_regions}. We refer to the rectangles covered in these steps as \EMPH{wide regions}.

What remains to show is that the remainder of the polygon can be covered with $n^2$ pieces, and thus the cost of performing local search on the rest of $P$ takes only $n^{f(1/\epsilon)}$ time for a computable function $f$. 

\begin{lemma}\label{lma:feasible_solution}
    After covering the wide regions of $P$, the remainder of $P$ can be covered with $O(\frac{n^2}{\epsilon})$ squares in $\poly (\frac{n^2}{\epsilon^2})$ time.
\end{lemma}
\begin{proof}
    Consider the partition of $P$ into rectangles by overlaying the \emph{horizontal} and \emph{vertical trapezoidalizations} of $P$. Since this is an arrangement of at most $4n$ line segments, we have at most $O(n^2)$ rectangles $R$. It suffices to show that $R$ is either in a \emph{wide region} or can be covered with $O(\frac{1}{\epsilon})$ squares.

    Each $R$ is the intersection of a rectangle $R_H$ from the \emph{horizontal trapezoidalization} and a rectangle $R_V$ from the \emph{vertical trapezoidalization}. Since the top and bottom sides of $R_V \subset \partial P$, we know that $R$ must inherit its height from $R_H$, or $h(R) = h(R_H)$. Similarly, $w(R) = w(R_V)$. Without loss of generality, assume $w(R) < h(R)$, since if they are equal we can cover with one square.

\begin{figure}[ht]
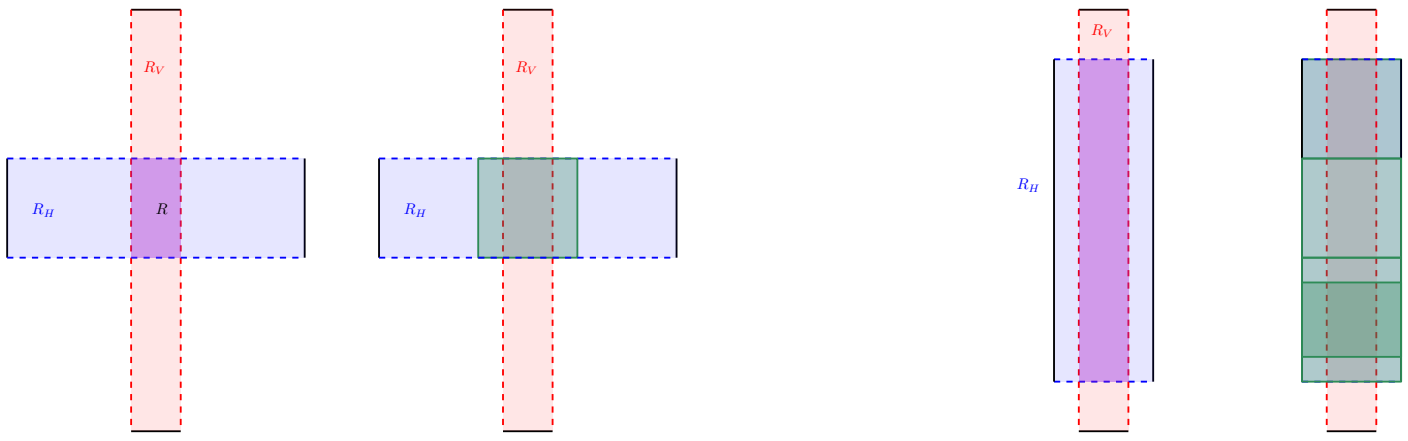

    \centering
    \includegraphics[height=0.2\linewidth,page=9]{sosa.pdf}
  \hspace{2cm}  \includegraphics[height=0.2\linewidth,page=10]{sosa.pdf}
    \caption{Covering the cells of the overlay of the two trapezoidalizations. Left: When the larger side of $R$ is the small side of $R_H$, we can cover with 1. Right: When the larger side of $R$ is the large side of $R_H$, we can cover with $\alpha(R_H)^{-1}$ many. }
    \label{fig:feasible_solution}
\end{figure}
    
    If $h(R_H) \leq w(R_H)$, then the height is the small side of $R_H$ and we can use 1 square of size $h(R_H)$ to cover the section of $R_H$ containing $R$. This is depicted in the left subfigure of Figure~\ref{fig:feasible_solution}. Otherwise, we have $\alpha(R_H) < 1$. We know that $\lceil \alpha(R_H)^{-1} \rceil \leq \frac{1}{\epsilon}$, otherwise it is a wide region and $R$ is already covered. This is depicted in the right subfigure of Figure~\ref{fig:feasible_solution}.
    
    Therefore, we can use Observation~\ref{obs:aspect_ratio_cover} to cover $R_H$ with $\lceil \alpha(R_H)^{-1} \rceil \leq \frac{1}{\epsilon}$ squares. This covers $R$ as a side effect as $R \subset R_H$. 
    
    Thus, in all cases, we use at most $O(\frac{1}{\epsilon})$ squares to cover $R$, and $O(\frac{n^2}{\epsilon})$ squares overall. This cover can straightforwardly constructed in $O(\frac{n^2}{\epsilon^2})$ time.
\end{proof}

This allows us to find a feasible solution in the case of \SquareCover, satisfying Corollary~\ref{cor:feasible_solution_alg}.

\feasible*
\begin{proof}[Proof of Corollary~\ref{cor:feasible_solution_alg}]

    First, we identify the \emph{wide regions} as in \EstimateSquareCover.  We let $\frac{1}{\epsilon} = 5$, since we only care about finding a feasible solution instead of an optimal one. Instead of setting aside wide regions for estimation, simply perform a greedy square cover on them using maximal squares. By Observations~\ref{obs:witnesses} and \ref{obs:aspect_ratio_cover}, this uses $O(\OPT)$ many pieces within each wide rectangle for a total of $O(n^2 \OPT)$. 
    
    For the remaining rectangles, it suffices to use Lemma~\ref{lma:feasible_solution} with $\epsilon = \frac{1}{5}$. 
\end{proof}

We now describe \EstimateSquareCover in full. First, (implicitly) cover all \emph{wide regions} using the approach from Observation~\ref{obs:aspect_ratio_cover}. Algorithmically, we just keep a running total and removing these from the \emph{responsibility region}. We then cover the rest of $P$ with $O(\frac{n^2}{\epsilon})$ squares using \ContinuousLocalSearch. For the feasible solution, we use Lemma~\ref{lma:feasible_solution}, and do the swaps as usual for \SquareCover. Once the feasible solution is whittled down to a $k$-local optimal, we return the sum of the running total from wide regions with the cardinality of the $k$-local optimal for a final count estimation. We give this as pseudocode in \EstimateSquareCover.

\begin{algorithm}[ht]
\caption{\EstimateSquareCover}\label{alg:estimate_square_cover}
\begin{algorithmic}[1]
\item[] \textbf{Input:} An orthogonal polygon with holes $P$, and a parameter $\epsilon$.
\item[] \textbf{Output:} A $(1+O(\epsilon))$ approximation for the cardinality of the minimum square cover of $P$.

\State $s \gets 0$
\State $U \gets P$
\State $\R \gets $ the rectangles of a \emph{vertical} trapezoidalization of $P$.
\For{$R \in \R$}
    \If{$\alpha(R) \geq  \frac{1}{\epsilon}+2$}
    \State $s \gets s + \lceil \alpha(R) \rceil$
    \State Remove $R$ from $U$. 
    \EndIf
\EndFor

\State $\R \gets $ the rectangles of a \emph{horizontal} trapezoidalization of $P$.
\For{$R \in \R$}
    \If{$\alpha(R)^{-1} \geq  \frac{1}{\epsilon}+2$}
    \State $s \gets s + \lceil \alpha(R)^{-1} \rceil$
    \State Remove $R$ from $U$.
    \EndIf
\EndFor

\State $s \gets s + \left| \ContinuousLocalSearch (U, P, \frac{1}{\epsilon^2}) \right|$.

\State \Return $s$.

\end{algorithmic}
\end{algorithm}

\inputsens*
\begin{proof}
    We use \EstimateSquareCover as described above and in the pseudocode. For the approximation factor, we charge the size of the coverage of wide regions to the witness points from Observation~\ref{obs:witnesses}, for which we use at most an additive factor 3 pieces per region. Since these witnesses lie a maximal-square's width inside of their respective wide regions, the witnesses cannot be covered by squares from the rest of $P$. We can charge this usage to an independent portion of $\OPT$, $\OPT_{wide}$\footnote{Between different rectangles from the same trapezoidalization, this suffices as a trapezoidalization forms a partition of $P$. For rectangles from different trapezoidalizations, we need the additional fact that the aspect ratio threshold makes it impossible for a wide region from the horizontal trapezoidalization to overlap with a wide region from the vertical trapezoidalization.}. Thus, covering the wide regions uses only $(1+{3}{\epsilon})\OPT_{wide}$ pieces in the worst case.

    For the remaining responsibility region, we use \ContinuousLocalSearch\footnote{An important remark is that within \ContinuousLocalSearch, we make use of the \FinishCover subroutine, which makes use of coordinates of vertices of $P$ to find candidate square locations. We must in the set of coordinates of vertices $P$ the coordinates of vertices of $U$, but this is already true by default since vertices of $U$ are derived from edge extensions and thus inherit their $x$-coordinates and $y$-coordinates from vertices of $P$.} to get a $k$-local optimal. By Corollary~\ref{cor:local_opts_good}, this uses at most $(1+O({\epsilon})) (\OPT - \OPT_{wide})$ squares. Thus, in total, we have a $(1+O(\epsilon))$-approximation. We can scale down the input $\epsilon$ to \EstimateSquareCover by a constant factor to get the intended $(1+\epsilon)$-approximation factor. 
    
    It remains to show the runtime. The first step, computing trapezoidal decompositions, can be done in $O(n \log n)$ time \cite{trapezoidalization}. Identifying and covering the wide regions takes $O(n)$ time total. Constructing the cover of the remainder of $P$ takes $O(\frac{n^2}{\epsilon})$ time, since we construct the arrangement induced by overlaying the two trapezoidalizations and then cover each rectangle using Lemma~\ref{lma:feasible_solution}. \ContinuousLocalSearch runs in time $O_\epsilon \left( (n+\OPT)^{O(\frac{1}{\epsilon^2})}\right)$, which by the $O(\frac{n^2}{\epsilon})$-sized feasible solution, implies a runtime of $O_\epsilon \left( n^{O(\frac{1}{\epsilon^2})}\right)$ in \EstimateSquareCover. This dominates the runtime overall.
\end{proof}

\end{document}